\documentclass[pdflatex,sn-nature]{sn-jnl}

\usepackage{graphicx}
\usepackage{multirow}
\usepackage{amsmath,amssymb,amsfonts}
\usepackage{amsthm}
\usepackage{mathrsfs}
\usepackage[title]{appendix}
\usepackage{xcolor}
\usepackage{textcomp}
\usepackage{manyfoot}
\usepackage{booktabs}
\usepackage{longtable}
\usepackage{array}
\usepackage{bm}
\usepackage{algorithm}
\usepackage{algorithmicx}
\usepackage{algpseudocode}
\usepackage{listings}
\usepackage[british]{babel}
\usepackage{microtype}

\theoremstyle{thmstyleone}

\theoremstyle{thmstyletwo}

\theoremstyle{thmstylethree}

\begin{document}

\title[an SMBH binary model of Ansky]{Ansky: Quasi-periodic eruptions in a supermassive black hole binary}

\author[1]{\fnm{Na} \sur{Wang}}\email{wangna9936@163.com}

\author*[1]{\fnm{Tong} \sur{Liu}}\email{tongliu@xmu.edu.cn}

\author[2,3]{\fnm{Yan-Qing} \sur{Qi}}\email{qiyanqing@nju.edu.cn}

\author[1]{\fnm{Jing-Tong} \sur{Xing}}\email{kriseme@163.com}

\affil[1]{\orgdiv{Department of Astronomy}, \orgname{Xiamen University}, \city{Xiamen}, \postcode{361005}, \state{Fujian}, \country{China}}

\affil[2]{\orgdiv{School of Astronomy and Space Science}, \orgname{Nanjing University}, \city{Nanjing}, \postcode{210023}, \state{Jiangsu}, \country{China}}

\affil[3]{\orgdiv{Key Laboratory of Modern Astronomy and Astrophysics, Ministry of Education}, \orgname{Nanjing University}, \city{Nanjing}, \postcode{210023}, \state{Jiangsu}, \country{China}}

\abstract{Quasi-periodic eruptions (QPEs) are recurrent soft X-ray flares from galactic nuclei whose physical origin remains uncertain. Ansky (ZTF19acnskyy) exhibits a remarkable long-term evolution: its recurrence intervals increased from $\sim$ 5 days in 2024 to $\sim$ 10 days in 2025 and $\sim$ 13.5 days in early 2026, while its peak X-ray luminosity evolved non-monotonically. Here we propose a hierarchical triple system comprising a central supermassive black hole (SMBH), a satellite black hole (sBH) crossing its accretion disc, and an outer SMBH companion. The companion perturbs both the sBH's orbit and the disc orientation, progressively changing their relative geometry. This evolution can reduce the number of effective disc crossings from two to one per orbit, producing distinct recurrence-interval regimes. Subsequent orbital energy exchange with the outer companion further increases the satellite's radial period. Constrained solely by the observed timing, our model qualitatively reproduces the non-monotonic luminosity evolution. Our results provide a dynamical explanation for Ansky's long-term evolution and suggest that QPE timing may offer a new probe of otherwise scarce and elusive SMBH companions in galactic nuclei.}

\maketitle

\section{Main}\label{sec:results}

Quasi-periodic eruptions (QPEs) are recurrent soft X-ray flares originating from galactic nuclei. Since their first identification in GSN 069, QPEs have been detected in approximately 13 sources \cite{2026arXiv260715359W}. They are characterised by typical blackbody temperatures of 50--250 eV and peak soft X-ray luminosities of $10^{42}\text{--}10^{44}\,\mathrm{erg\,s^{-1}}$. Individual eruptions last from tens of minutes to about one day, with recurrence intervals ranging from a few hours to more than ten days \cite{2019Natur.573..381M,2025NatAs...9..895H,2025A&A...703A.263H}. Despite the growing number of known QPE sources, their physical origin remains poorly understood. Proposed models broadly fall into three categories: accretion disc instabilities \cite{2022ApJ...928L..18P}, periodic mass transfer from orbiting companions \cite{2022MNRAS.515.4344K}, and interactions between orbiting objects and accretion discs \cite{2023ApJ...957...34L}. These mechanisms predict different recurrence timescales, eruption durations, and radiative properties.

ZTF19acnskyy (hereafter Ansky), hosted by the galaxy SDSS J133519.91+072807.4, is one of the QPE sources known to exhibit particularly pronounced long-term timing evolution. Its host galaxy is located at a redshift of $z=0.024$, and the mass of its central supermassive black hole (SMBH) is estimated to be $10^6\text{--}10^7\,M_\odot$ \cite{2024A&A...688A.157S,2025NatAs...9..895H,2026ApJ..1000L..57G}, where $M_\odot$ is the solar mass. The most striking timing feature of Ansky is the substantial increase in its QPE recurrence intervals, from approximately 5 days in 2024 to about 10 days in 2025, and further to approximately 13.5 days in early 2026 \cite{2025A&A...703A.263H,2026ApJ..1001L...6C}. In our measurements, its peak X-ray luminosity initially increases and subsequently declines, with peak values reaching approximately $(2\text{--}4)\times10^{43}\,\mathrm{erg\,s^{-1}}$ (Figure~\ref{fig1}(b)). Recurrent ultraviolet brightenings were also observed between June and August 2025 \cite{2026ApJ..1000L..57G}. These properties suggest that the long-term evolution of Ansky involves changes in the eruption recurrence intervals and may also reflect the coupled evolution of the underlying dynamical geometry and radiative processes.

The remarkable increase in the recurrence intervals of Ansky poses a significant challenge to existing QPE models. Models dominated by orbital decay generally predict shorter orbital periods, in contrast to the pronounced positive period derivative observed in Ansky \cite{2025ApJ...985..242Z,2026ApJ..1001L...6C}. Hern\'andez-Garc\'ia et al.~\cite{2025A&A...703A.263H} proposed possible physical mechanisms for the near-doubling of the recurrence intervals, but these explanations remain qualitative and cannot fully account for the long-term evolution of Ansky. Chakraborty et al.~\cite{2026ApJ..1001L...6C} further investigated several mechanisms that could produce a positive period derivative and concluded that none of the models considered could fully explain the observations. Therefore, a unified quantitative dynamical explanation for the near-doubling of the recurrence intervals, their subsequent sustained growth and the non-monotonic evolution of Ansky's peak X-ray luminosity remains lacking.

We proposed that in the hierarchical triple system, gravitational perturbations from the outer SMBH of mass $M_2$ affect both the orbit of the satellite black hole (sBH) of mass $m_{\rm sBH}$ and the dynamically warped accretion disc surrounding the central SMBH of mass $M_1$. The long-term evolution of the orbit and disc jointly changes the relative geometry between the satellite orbit and the local disc plane. This modulates the occurrence times, locations, and radiative properties of effective disc-crossing events. Figure~\ref{fig1} compares the predicted recurrence intervals and peak X-ray luminosities with the observations of Ansky.

The model produces two distinct regimes of QPE recurrence intervals (Figure~\ref{fig1}(a)). When the sBH undergoes two effective disc crossings per orbital period, the intervals between successive flares are mainly clustered around $4$--$6\,{\rm days}$. When only one effective crossing occurs per orbit, the recurrence intervals increase to $\sim$ $11\,{\rm days}$. These two regimes are broadly consistent with the observed increase in Ansky's recurrence intervals from $\sim$ $5\,{\rm days}$ in 2024 to $10$--$12\,{\rm days}$ in 2025. Notably, during the one-crossing regime, the recurrence intervals continue to increase with time, as also observed in Ansky \cite{2026ApJ..1001L...6C}. This indicates that the long-term timing evolution of Ansky involves not only changes in the number of effective disc crossings but also the continued evolution of the relative orbit--disc geometry within the one-crossing regime.

In addition to the recurrence intervals, Ansky's peak X-ray luminosity exhibits pronounced non-monotonic long-term evolution (Figure~\ref{fig1}(b)). The observed flare luminosities were relatively low in 2024, subsequently increased to $\sim$ $4\times10^{43}\,{\rm erg\,s^{-1}}$, and gradually declined at later times. The timing-constrained model samples predict a similar overall trend, with the peak X-ray luminosity initially increasing and subsequently decreasing, reaching a characteristic scale of approximately $10^{43}\,{\rm erg\,s^{-1}}$. The model therefore qualitatively reproduces the observed luminosity evolution. In addition, the timing-constrained models predict an overall increase in the flare full width at half-maximum (FWHM). Some representative models exhibit a trend similar to that observed (Extended Data Figure~\ref{Efig1}). Neither the peak luminosities nor the FWHMs are included in the current Markov chain Monte Carlo (MCMC) likelihood. These comparisons therefore represent additional predictions of the timing-constrained models rather than direct fits to the radiative observable.

To further investigate the physical origin of these observational trends, we examine the long-term evolution of the relative orbit--disc geometry and local collision conditions (Extended Data Figures~\ref{Efig2} and \ref{Efig3}). Changes in the crossing geometry alter the disc-crossing radii and hence the local surface densities, as well as the relative velocities. These variations affect the effective traversed column densities, the energy deposited in individual collisions, and the resulting ejecta masses. They also modify the energy-injection and photon-escape timescales, thereby influencing the peak luminosities and durations of individual flares. The collision energetics and characteristic timescales are based on our previous model of sBH--accretion disc interactions \cite{2026arXiv260819796W}. We calculate the time-dependent radiative response as described in Methods. In addition, during the single-crossing regime, the positive cumulative tidal work exerted by the external SMBH drives a continued increase in the radial period of the inner orbit (Extended Data Figure~\ref{Efig3}(b)), which may be the primary cause of the continued increase in QPE recurrence intervals.

Overall, our calculations show that the joint evolution of the satellite orbit and the dynamically warped disc, driven by gravitational perturbations from the outer SMBH, can produce the two main recurrence-interval regimes observed in Ansky. The model further predicts a continued increase in the recurrence intervals during the one-crossing regime. Within the same dynamical framework, it also qualitatively reproduces the non-monotonic evolution of the peak X-ray luminosity and an overall increase in FWHM. These results suggest that gravitational perturbations from an external SMBH companion may provide a unified dynamical explanation for the long-term QPE evolution observed in Ansky.

\begin{figure}[htp]
\centering
\includegraphics[width=1\textwidth]{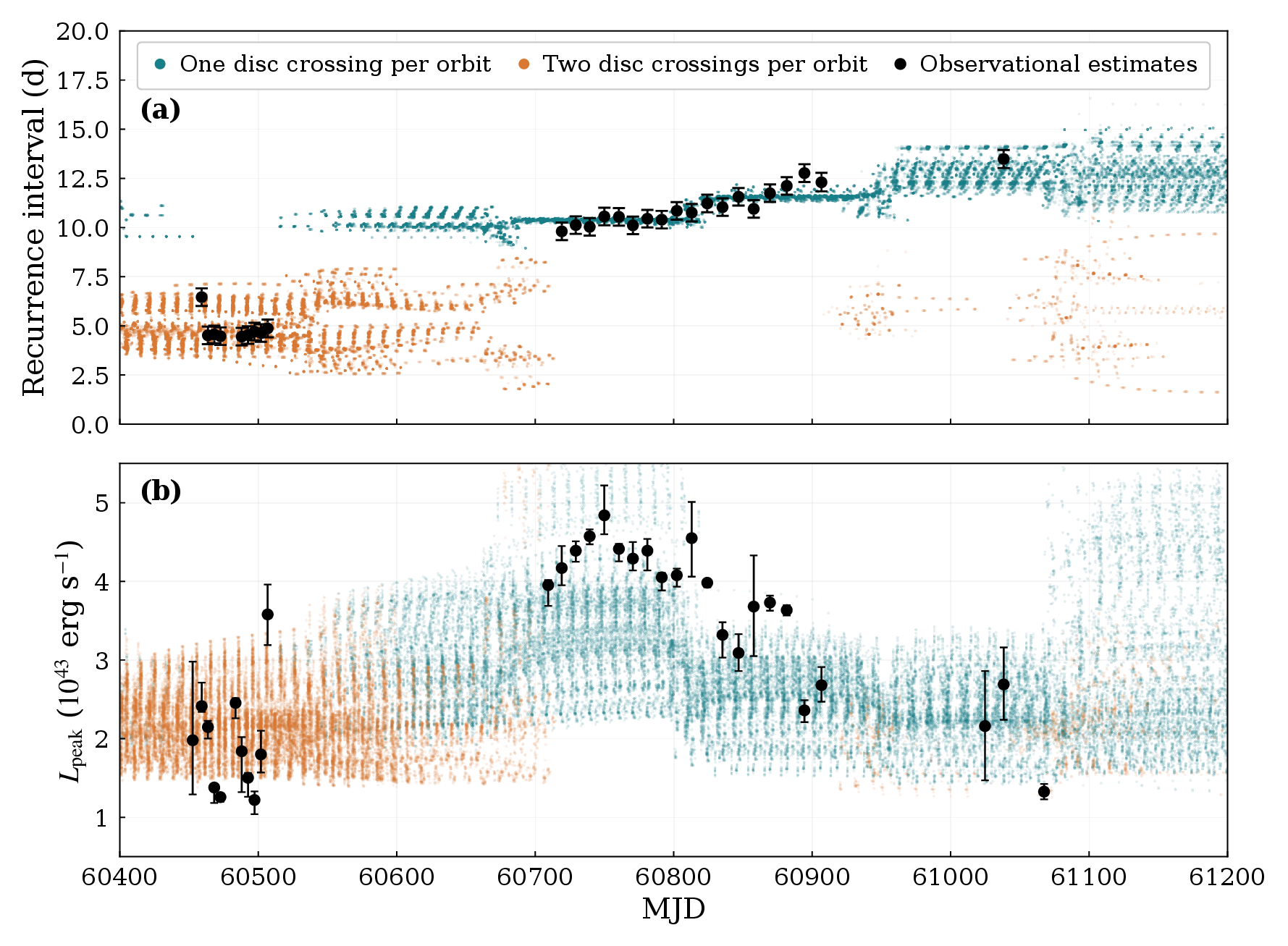}
\caption{Posterior predictive distributions of QPE recurrence intervals and peak X-ray luminosities in Ansky. Panels (a) and (b) show recurrence intervals and peak luminosities, respectively. Coloured points represent model predictions from 1000 parameter vectors randomly drawn from the full timing posterior retained after burn-in. Teal and orange indicate regimes with one and two disc crossings per orbit, respectively. Black points with error bars show the observational estimates. The likelihood is based solely on QPE recurrence intervals; the model peak luminosities in panel (b) are predictions from the timing-constrained model and are not included in the likelihood. Recurrence intervals are plotted at the modified Julian date (MJD) of the later peak in each pair; intervals spanning identified observational gaps are omitted.}
\label{fig1}
\end{figure}

Our study provides a unified dynamical explanation for the long-term evolution of Ansky. Previous studies have explored rigid disc precession and relativistic disc warping to explain variations in recurrence intervals and eruption amplitudes in QPE sources such as GSN 069 \cite{2023A&A...675A.100F,2026arXiv260524905C} or invoked light-travel-time effects induced by an outer SMBH to explain the periodic timing modulation in GSN 069 \cite{2025A&A...693A.179M}. These studies did not address the distinctive long-term evolution of Ansky. Our model identifies two distinct physical mechanisms through which the gravitational perturbations of an outer SMBH drive Ansky's timing evolution. Changes in the relative geometry between the inner orbit and the dynamically evolving warped disc alter the number of effective disc crossings, driving transitions between the long- and short-interval regimes. Orbital energy exchange between the outer SMBH and the inner orbit further increases the inner radial period, leading to continued growth in the recurrence intervals during the single-crossing regime.

To examine the energy exchange underlying the long-interval regime, we analysed the orbital energy budget of the 1000 randomly selected posterior samples shown in Figure~\ref{fig1} over the MJD range 60700--61100. The cumulative Newtonian tidal work per unit mass exerted by the outer SMBH is positive in all samples. We quantify its contribution as $f_{\rm tide}=W_{\rm tide}/\Delta\varepsilon_{\rm in}$, where $W_{\rm tide}$ is the cumulative Newtonian tidal work per unit mass and $\Delta\varepsilon_{\rm in}$ is the net change in the Newtonian specific orbital energy of the inner orbit. The median value of $f_{\rm tide}$ is approximately 100\%. For an instantaneous osculating Keplerian orbit, the specific orbital energy and characteristic period are related by $P_{\rm Kep,in}=2\pi G(M_1+m_{\rm sBH})/(-2\varepsilon_{\rm in})^{3/2}$ \cite{1999ssd..book.....M}, where $\varepsilon_{\rm in}<0$ is the specific orbital energy of the inner orbit. An increase in the specific orbital energy weakens the orbital binding, increases the semimajor axis, and lengthens the characteristic Keplerian period. This behaviour is consistent with the radial-period growth obtained from the direct three-body integrations, indicating that orbital energy exchange with the outer SMBH is the main driver of the continued increase in recurrence intervals during the single-crossing regime.

For the accretion disc, we adopt the linear bending-wave equations to describe its precession and warping under the external tidal torque \cite{LubowOgilvie2000}. We quantify the warp using the dimensionless amplitude $\psi=|\partial\boldsymbol{\ell}/\partial\ln R|$, where $\boldsymbol{\ell}$ is the local unit angular momentum vector and $R$ is the disc radius. Among the 1000 posterior samples used in Figure~\ref{fig1}, the maximum warp amplitude is $\psi_{\max}=0.0198$, below the local disc aspect ratio of $H/R\simeq0.044$ at the corresponding radius. Moreover, every model satisfies $\psi < H/R$ at the radius of its maximum warp amplitude. These results indicate that the discs remain weakly warped over the simulated interval, supporting the use of the linear bending-wave approximation. However, a small warp amplitude does not imply that the disc orientation remains fixed. Its orientation relative to the sBH's orbit can still evolve over time and modify the crossing geometry. The present model does not independently evolve the disc eccentricity or include the full non-linear hydrodynamic response. These effects require further investigation \cite{2017MNRAS.469.4292L,2006MNRAS.365..977O}.

To investigate the long-term dynamical evolution of the triple system, we directly integrated the three-body equations for 1000 randomly selected initial conditions. Distant-ejection criteria have been used to distinguish genuine escape from temporary excursions in three-body systems \cite{2007MNRAS.379L..21M,2022A&A...661A..61T}. These criteria combine the separation and relative motion of a candidate escaper with its orbital energy relative to the remaining binary. Following the criterion adopted by Toonen et al.~\cite{2022A&A...661A..61T}, we identify an escaper only when all three of the following conditions are satisfied: $\Delta r \geq 100a_{\rm bin}, \dot{\Delta r}>0$, and $\varepsilon_{\rm esc}>0$, where $\Delta r$ is the distance between the candidate escaper and the centre of mass of the remaining binary, and $a_{\rm bin}$ is the semimajor axis of the remaining binary. The condition $\dot{\Delta r}>0$ indicates that the candidate escaper is moving away from the binary, while $\varepsilon_{\rm esc}$ is its specific orbital energy relative to the remaining binary. We also require the remaining pair to form a gravitationally bound binary. Of the 1000 realisations, 963 satisfy the ejection criterion within 1000 initial outer orbital periods. The mean ejection time is approximately 78 initial outer orbital periods after MJD 60400, corresponding to about 30 years. In all these cases, the ejected body is the sBH, while the two SMBHs remain bound to each other, leaving behind an SMBH binary. The remaining 37 realisations do not meet the ejection criterion within 1000 initial outer orbital periods. These results indicate that the triple configuration has a finite dynamical lifetime in most realisations, with the original disc-crossing activity ultimately ending as a consequence of the sBH's ejection.

The model parameters are constrained solely by the QPE timing information, leaving the X-ray peak luminosities and FWHMs as additional tests of the model predictions. Although neither observable is included in the likelihood, the model qualitatively reproduces the non-monotonic luminosity evolution and predicts an overall increase in flare durations. These results provide additional support for the proposed dynamical and radiative framework. However, the model does not fully reproduce the observed luminosities and flare durations. This may be related to the fixed radiative efficiency and the simplified prescriptions for energy injection and photon escape. In addition, we do not evolve the changes in disc structure caused by local heating, gas ejection, or material redistribution during repeated crossings. Such feedback may alter the gas environment encountered by subsequent crossings and thereby affect the radiative properties of the flares \cite{2026ApJ..1006L..50L}.

Long-term X-ray monitoring will help to further constrain the timing and radiative evolution of Ansky and test the proposed dynamical mechanism. Given the limited temporal coverage of current observations, the subsequent evolution of its recurrence intervals remains uncertain. Gravitationally bound SMBH binaries are difficult to identify electromagnetically \cite{2019MNRAS.485.1579K,2022LRR....25....3B}. The specific dynamical configuration required by our model suggests that QPE sources with Ansky-like timing evolution may be uncommon. Nevertheless, the long-term timing evolution of QPEs may offer a new way to probe otherwise difficult-to-detect SMBH companions in galactic nuclei. However, the agreement between our model and the observations does not independently establish the presence of a second SMBH in the host galaxy of Ansky.

\section{Methods}\label{sec11}
\label{sec:model}

\subsection{Data}

We analysed the available X-ray observations of Ansky obtained with the Neutron Star Interior Composition Explorer (NICER) \cite{2016SPIE.9905E..1HG}, the X-ray Multi-Mirror Mission (XMM-Newton) \cite{2001A&A...365L...1J}, and the Swift X-Ray Telescope (XRT) \cite{2005SSRv..120..165B} to investigate the temporal and radiative properties of its QPEs. For all spectral analyses, we adopted a Galactic neutral hydrogen column density of $N_{\rm H}=2.6\times10^{20}\,\mathrm{cm^{-2}}$ and a redshift of $z=0.024$. The 0.3--2\,keV fluxes were converted into luminosities using a luminosity distance of $D_{\rm L}=104.68\,\mathrm{Mpc}$. The resulting X-ray light curves and QPE properties are presented in Extended Data Figure~\ref{Efig4} and Extended Data Table~\ref{etab1}, respectively.

\subsubsection{Observations and data analysis}

\textit{NICER data reduction.} The NICER X-ray Timing Instrument \cite{2016SPIE.9905E..1HG} observed Ansky from 2024 May 19 to 2025 June 10, covering 313 observations, each identified by an observation identifier (ObsID). The data were processed using High Energy Astrophysics Software (HEASoft) v6.35.1 and NICER Data Analysis System (NICERDAS) v14. We divided the good time intervals (GTIs) into segments with a maximum duration of 200 s \cite{2025NatAs...9..895H,2025A&A...703A.263H}. We screened the focal plane modules (FPMs) in each GTI using their count rates in the 0--0.2 keV and 5--15 keV bands. An FPM was excluded from a given GTI if its count rate in either band exceeded the corresponding mean rate across all GTIs within the same ObsID by more than $4\sigma$, where $\sigma$ is the standard deviation of the corresponding count-rate distribution.

\enlargethispage{8pt}
We modelled the background with the SCORPEON model\footnote{\url{https://heasarc.gsfc.nasa.gov/docs/software/lheasoft/help/niscorpeon.html}} and the source with an absorbed blackbody (\texttt{tbabs}$\times$\texttt{zbbody}). The normalisations of the solar wind charge exchange oxygen emission lines were allowed to vary freely. The fitting energy range depended on the orbital day/night conditions. We adopted 0.25--10\,keV for night-time data and 0.38--10\,keV for day-time data in both observing epochs \cite{2025NatAs...9..895H,2026ApJ..1001L...6C}. The spectra were optimally grouped using \texttt{ftgrouppha}, with \texttt{grouptype=optmin} and \texttt{groupscale=10} \cite{2016A&A...587A.151K}. Spectral fitting was performed using the Cash statistic \cite{1979ApJ...228..939C}. The detection criteria differed between the two periods. For 2024, a GTI was classified as a detection if the lower bound of the $1\sigma$ profile interval for the blackbody normalisation was greater than zero \cite{2025NatAs...9..895H}. For 2025, a detection required a decrease of $\Delta C_{\rm stat}\geq25$ in the Cash statistic when the source component was included relative to the background-only model \cite{2025A&A...703A.263H}. For non-detections, we fixed the blackbody temperature at $kT=100\,\mathrm{eV}$ ($k$ is Boltzmann's constant and $T$ is the blackbody temperature) and calculated nominal one-sided 95\% conditional flux upper limits using \mbox{$\Delta C_{\rm stat}=2.71$}.

\textit{XMM-Newton data reduction.} We analysed seven observations of Ansky obtained with the European Photon Imaging Camera pn detector (EPIC-pn), including three observations from 2024 (ObsIDs 0935191401--0935191601) and four from 2025 (ObsIDs 0964540101--0964540401). The data were processed with the XMM-Newton Science Analysis System (SAS) v22.1.0, starting from the archived calibrated event files. We selected science events with $\mathrm{PATTERN}\leq4$ and $\mathrm{FLAG}=0$, where \texttt{PATTERN} and \texttt{FLAG} are the event pattern code and quality flag, respectively. For 2024, we used a circular source region of radius $33^{\prime\prime}$ and a background annulus spanning $40$--$60^{\prime\prime}$ \cite{2025NatAs...9..895H}. To mitigate pile-up, we excluded the central $5^{\prime\prime}$ and $10^{\prime\prime}$ for ObsIDs 0935191401 and 0935191601, respectively, using previously tested radii \cite{2025ApJ...984..124C}. For 2025, we used circular source and source-free background regions of radii $33^{\prime\prime}$ and $60^{\prime\prime}$, respectively, excluding intervals with a 10--12\,keV count rate of $\geq1\,\mathrm{count\,s^{-1}}$ \cite{2026ApJ..1001L...6C}.

Source and background spectra were extracted using \texttt{evselect}. Time-resolved spectra were extracted in 1\,ks intervals for the eruptive observations, whereas time-integrated spectra were used for the quiescent observations. The source fluxes in 0.3--2\,keV band were determined by fitting the source and background spectra with the corresponding response files using the W statistic in the X-ray spectral fitting package XSPEC \cite{1996ASPC..101...17A,XSPECManualWStatistic}. The eruptive spectra were modelled with \texttt{tbabs}$\times$\texttt{zbbody}. An additional \texttt{gabs} component was included in two 2024 spectra to account for empirical absorption features. The quiescent spectra were fitted with \texttt{tbabs}$\times$\texttt{zashift}$\times$\texttt{diskbb}. The spectral models were guided by previous analyses \cite{2025NatAs...9..895H,2025ApJ...984..124C}.

\enlargethispage{10pt}
\textit{Swift/XRT data reduction.} Swift/XRT data were obtained from the Living Swift-XRT Point Source (LSXPS) catalogue\footnote{\url{https://www.swift.ac.uk/LSXPS}} \cite{2023MNRAS.518..174E}. The sample comprises 294 light-curve records from 270 ObsIDs, spanning 2024 May 16 to 2026 January 28. We extracted the 0.3--10 keV count rates, asymmetric statistical uncertainties, and upper limits from photon-counting mode observations. Following Evans et al.\ \cite{2009MNRAS.397.1177E}, we converted the LSXPS total-band count rates into 0.3--2 keV fluxes using observation-specific energy conversion factors (ECFs) based on \texttt{tbabs}$\times$\texttt{zbbody}. The flux uncertainties and $3\sigma$ upper limits were derived from the catalogued values using the corresponding ECFs.

\subsubsection{X-ray flare profiles}\label{X-ray flare}

We adopt the asymmetric exponential rise-and-decay model \cite{2022A&A...662A..49A,2026ApJ..1001L...6C}. We fit the observed 0.3--2\,keV X-ray luminosity light curve of each QPE separately:
\begin{equation}
\begin{aligned}
L_{\rm QPE}(t)=
&\begin{cases}
0,
& t\leq t_{\rm peak}-t_{\rm as},\\[4pt]
L_{\rm peak}\lambda
e^{\tau_1/(t_{\rm peak}-t_{\rm as}-t)},
& t_{\rm peak}-t_{\rm as}<t<t_{\rm peak},\\[4pt]
L_{\rm peak}\exp\!\left[-\frac{t-t_{\rm peak}}{\tau_2}\right],
& t\geq t_{\rm peak},
\end{cases}
\end{aligned}
\label{eq:data-flare-profile}
\end{equation}
where $L_{\rm QPE}(t)$ is the QPE flare luminosity above the baseline, $t$ denotes time, $\lambda=\exp\!\big(\sqrt{\tau_1/\tau_2}\big)$ is a normalisation factor, and $t_{\rm as}=\sqrt{\tau_1\tau_2}$ is the interval between the flare onset and the peak. Here, $L_{\rm peak}$ is the peak flare amplitude, $t_{\rm peak}$ is the peak time, and $\tau_1$ and $\tau_2$ are the characteristic timescales controlling the rising and decaying profiles, respectively. The amplitude $L_{\rm peak}$ represents the flare luminosity above the quiescent baseline. The total source luminosity at the peak is therefore $B+L_{\rm peak}$, where $B$ is the fixed quiescent baseline luminosity and is not treated as an additional free parameter. The total source luminosity is therefore $B$ for $t\leq t_{\rm peak}-t_{\rm as}$. Following the quiescent X-ray luminosity measurements from XMM-Newton observations \cite{2026ApJ..1001L...6C}, we adopt $B_{2024}=4.1\times10^{40}\,\mathrm{erg\,s^{-1}}$ and $B_{2025}=2.9\times10^{40}\,\mathrm{erg\,s^{-1}}$. For 2026, we adopt the 2025 value as a working assumption.

We use UltraNest \cite{2021JOSS....6.3001B} to sample the posterior distributions of freely fitted peak times. We report the posterior median as the best estimate and use the 16th and 84th percentiles to determine the statistical uncertainties \cite{2022A&A...662A..49A}. To account for the uncertainty associated with the empirical flare profile, we add a systematic uncertainty of 0.1\,days in quadrature to each side of the statistical uncertainty in the peak time \cite{2026ApJ..1001L...6C}. The recurrence interval is calculated as the time difference between two consecutive QPE peaks. Its uncertainty is obtained by propagating the uncertainties in the two peak times, including the additional 0.1-day systematic term assigned to each peak.

\subsection{Three-body orbital dynamics}
\label{subsec:three-body-orbital}

We consider a hierarchical triple system consisting of the central SMBH of mass $M_1$, an sBH of mass $m_{\rm sBH}$, and an outer SMBH of mass $M_2$. The sBH moves along an inner orbit around $M_1$ and repeatedly crosses its accretion disc. The outer SMBH perturbs the long-term evolution of the inner orbit through gravitational interactions. To follow the orbital motion of the sBH and determine its successive disc crossings, we directly integrate the three-body equations of motion. We include the full Newtonian gravitational interactions and first post-Newtonian (1PN) corrections.

\subsubsection{Initial orbital configuration and coordinates}
We construct the initial configuration of the hierarchical triple system using Jacobi coordinates. The inner orbit describes the motion of the sBH relative to $M_1$, whereas the outer orbit describes the motion of $M_2$ relative to the centre of mass of the inner binary. We use $m\equiv m_{\rm sBH}$ for the sBH mass. The corresponding relative position vectors are
\begin{equation}
	\boldsymbol r_{\rm in} = \boldsymbol r_m-\boldsymbol r_1,
	\label{eq:jacobi-inner-coordinate}
\end{equation}
and
\begin{equation}
	\boldsymbol r_{\rm out} = \boldsymbol r_2-\frac{M_1\boldsymbol r_1+m\boldsymbol r_m}{M_1+m},
	\label{eq:jacobi-outer-coordinate}
\end{equation}
where $\boldsymbol r_1$, $\boldsymbol r_m$, and $\boldsymbol r_2$ denote the position vectors of $M_{1}$, $m$, and $M_{2}$, respectively. The corresponding relative velocities follow by differentiating these expressions with respect to time. We choose the initial angular momentum direction of the outer orbit as the global $z$-axis and adopt the outer orbital plane as the reference plane. The initial orbital parameters are listed in Extended Data Table~\ref{etab2}. The orientation of the accretion disc is specified by its inclination $I_{\rm disc,0}$ relative to the outer orbital plane and its longitude of ascending node $\Omega_{\rm disc,0}$. The initial orientation of the inner orbit is determined by its mutual inclination $i_{\rm in,d,0}$ with respect to the disc and the azimuthal angle $\phi_0$ of the orbit--disc line of nodes, measured in the initial disc plane. The initial argument of pericentre of the inner orbit, $\omega_{\rm in,d,0}$, is measured in the inner orbital plane from its ascending intersection with the initial disc plane.

We use the subscript $k\in\{\mathrm{in},\mathrm{out}\}$ to denote the inner and outer orbits, and the subscript $0$ to denote the initial epoch. For a given initial mean anomaly $M_{k,0}$ and eccentricity $e_{k,0}$, the eccentric anomaly $E_{k,0}$ is obtained by solving Kepler's equation, $ M_{k,0}=E_{k,0}-e_{k,0}\sin E_{k,0}$. The initial relative position and velocity of each orbit are then given by
\begin{equation}
	\boldsymbol r_{k,0} = a_{k,0}\Big[(\cos E_{k,0}-e_{k,0})\hat{\boldsymbol p}_k
	+\sqrt{1-e_{k,0}^{2}}\sin E_{k,0}\hat{\boldsymbol q}_k\Big],
	\label{eq:initial-relative-position}
\end{equation}
and
\begin{equation}
	\boldsymbol v_{k,0} = \frac{\sqrt{G\mathcal M_k/a_{k,0}}}{1-e_{k,0}\cos E_{k,0}}
	\Big[-\sin E_{k,0}\hat{\boldsymbol p}_k
	+\sqrt{1-e_{k,0}^{2}}\cos E_{k,0}\hat{\boldsymbol q}_k\Big].
	\label{eq:initial-relative-velocity}
\end{equation}
Here, $a_{k,0}$ and $e_{k,0}$ are the initial semimajor axis and eccentricity, respectively, $\boldsymbol v_{k,0}$ is the initial relative velocity, and $G$ is the gravitational constant. The unit vectors $\hat{\boldsymbol p}_k$ and $\hat{\boldsymbol q}_k$ point towards the pericentre and along the tangential direction of motion at pericentre, respectively. We define the total mass of the inner binary as $M_{\rm bin}=M_1+m$ and the total mass of the triple system as $M_{\rm tot}=M_1+m+M_2$. The mass parameters in Equation~(\ref{eq:initial-relative-velocity}) are therefore $\mathcal M_{\rm in}=M_{\rm bin}$ and $\mathcal M_{\rm out}=M_{\rm tot}$. The initial semimajor axis of the inner orbit is determined from Kepler's third law, $a_{\rm in,0} =[G(M_1+m_{\rm sBH})P_{\rm in,0}^{2}/4\pi^2]^{1/3}$, where $P_{\rm in,0}$ is the initial inner orbital period.

To transform the two Jacobi relative orbits into the initial states of the three black holes in a common reference frame, we place the origin at the Newtonian centre of mass of the triple system and set its total Newtonian linear momentum to zero ($\sum_i m_i\boldsymbol r_{i,0}=\boldsymbol 0$ and $\sum_i m_i\boldsymbol v_{i,0}=\boldsymbol 0$), where $m_i$ denotes the mass of body $i$, and $\boldsymbol r_{i,0}$ and $\boldsymbol v_{i,0}$ are its initial position and velocity vectors. Using the Jacobi coordinate definitions and these centre-of-mass conditions, we obtain the initial positions and velocities through the mass-weighted transformation:
\begin{equation}
	\begin{pmatrix}
		\boldsymbol X_{1,0}\\[4pt]
		\boldsymbol X_{m,0}\\[4pt]
		\boldsymbol X_{2,0}
	\end{pmatrix}
	=
	\begin{pmatrix}
		-\dfrac{m}{M_{\rm bin}}
		&
		-\dfrac{M_2}{M_{\rm tot}}\\[10pt]
		\dfrac{M_1}{M_{\rm bin}}
		&
		-\dfrac{M_2}{M_{\rm tot}}\\[10pt]
		0
		&
		\dfrac{M_{\rm bin}}{M_{\rm tot}}
	\end{pmatrix}
	\begin{pmatrix}
		\boldsymbol X_{\rm in,0}\\[4pt]
		\boldsymbol X_{\rm out,0}
	\end{pmatrix},
	\qquad
	\boldsymbol X\in
	\{\boldsymbol r,\boldsymbol v\}.
	\label{eq:jacobi-transformation}
\end{equation}
Here, $\boldsymbol X$ represents either the position vector $\boldsymbol r$ or the velocity vector $\boldsymbol v$. Applying Equation~(\ref{eq:jacobi-transformation}) to both quantities recovers the prescribed Jacobi relative states while satisfying the Newtonian centre-of-mass constraints. The resulting positions and velocities provide the initial conditions for the subsequent three-body integration.

\subsubsection{Three-body equations of motion}

Starting from these initial conditions, we directly integrate the Newtonian gravitational interactions among the three point masses, including 1PN corrections. The equations of motion for body $i$ can be written as
\begin{equation}
	\frac{{\rm d}\boldsymbol r_i}{{\rm d}t} = \boldsymbol v_i,
	\label{eq:three-body-position}
\end{equation}
and
\begin{equation}
	\frac{{\rm d}\boldsymbol v_i}{{\rm d}t}
	= -G\sum_{j\ne i}m_j
	\frac{\boldsymbol r_i-\boldsymbol r_j}
	{|\boldsymbol r_i-\boldsymbol r_j|^3}
	+\boldsymbol a_{i,\rm 1PN},
	\label{eq:three-body-velocity}
\end{equation}
where $t$ is time, $\boldsymbol v_i$ is the velocity vector of body $i$, and $\boldsymbol a_{i,\rm 1PN}$ is its 1PN acceleration. We calculate this correction using the Einstein--Infeld--Hoffmann equations of motion \cite{Einstein1938,Will2014}. We define the relative position vector and separation between bodies $i$ and $j$ as $\boldsymbol x_{ij}=\boldsymbol r_i-\boldsymbol r_j$ and $r_{ij}=|\boldsymbol x_{ij}|$, respectively. The Newtonian gravitational potential at the position of body $i$ is defined as $ U_i=G\sum_{k\ne i}({m_k}/{r_{ik}})$. At 1PN order, the acceleration correction is
\begin{align}
\boldsymbol a_{i,\rm 1PN} &= \frac{G}{c^2}\sum_{j\ne i}m_j\Bigg\{\frac{\boldsymbol x_{ij}}{r_{ij}^{3}}C_{ij} 
+\frac{\boldsymbol v_i-\boldsymbol v_j}{r_{ij}^{3}}\left[\boldsymbol x_{ij}\cdot(4\boldsymbol v_i-3\boldsymbol v_j)\right] 
+\frac{7}{2r_{ij}}\boldsymbol a_{j,\rm N}\Bigg\},
\label{eq:eih-acceleration}
\end{align}
where $c$ is the speed of light, $\boldsymbol a_{j,\rm N}$ is the Newtonian acceleration of body $j$, and the potential- and velocity-dependent coefficient is $ C_{ij}= 4U_i+U_j-v_i^2-2v_j^2+4\boldsymbol v_i\cdot\boldsymbol v_j +\frac{3(\boldsymbol x_{ij}\cdot\boldsymbol v_j)^2}{2r_{ij}^{2}}+0.5\boldsymbol x_{ij}\cdot\boldsymbol a_{j,\rm N}$. Here, $v_i=|\boldsymbol v_i|$ and $v_j=|\boldsymbol v_j|$ denote the speed magnitudes of bodies $i$ and $j$, respectively. The three terms in Equation~(\ref{eq:eih-acceleration}) account for potential- and velocity-dependent radial corrections, velocity-dependent interactions, and acceleration coupling among the bodies.

\subsubsection{Numerical integration and orbital reconstruction}
We solve the three-body equations of motion using the eighth-order adaptive Runge--Kutta integrator DOP853 \cite{Hairer1993}. Time is normalised by the dynamical time $T_{\rm dyn}=(a_{\rm in,0}^{3}/GM_1)^{1/2}$. The relative and absolute tolerances are set to $2\times10^{-10}$ and $2\times10^{-12}$, respectively. The maximum dimensionless integration step is limited to $2\pi\times0.03$. We then use the \texttt{CubicSpline} routine in SciPy \cite{Virtanen2020} to interpolate the positions and velocities of all three bodies. This provides continuous three-dimensional orbital states, from which we calculate the position $\boldsymbol r_{\rm in}(t)$ and orbital velocity $\boldsymbol v_{\rm in}(t)$ of the sBH relative to the central black hole.

The radial period $P_{\rm r}$ of the inner orbit is defined as the time interval between successive pericentre passages \cite{2016MNRAS.460.2445I}, identified from the local minima of $|\boldsymbol r_{\rm in}(t)|$. The source-frame radial periods are converted to the observer frame by multiplying by $(1+z)$. The energy and work calculations below use source-frame times and velocities. To investigate the evolution of the inner orbital energy, we calculate the Newtonian specific orbital energy $\varepsilon_{\rm in}=|\boldsymbol v_{\rm in}|^2/2 -GM_{\rm bin}/|\boldsymbol r_{\rm in}|$ \cite{1999ssd..book.....M}. The cumulative Newtonian tidal work per unit mass exerted by the outer SMBH is calculated as
\begin{equation}
	W_{\rm tide}=
	\int_{t_1}^{t_2}
	\boldsymbol v_{\rm in}\cdot
	\boldsymbol a_{\rm tide}\,{\rm d}t,
	\label{eq:tidal-work}
\end{equation}
where $t_1$ and $t_2$ delimit the integration interval, and $\boldsymbol a_{\rm tide}$ is the difference between the Newtonian accelerations exerted by $M_2$ on the sBH and the central SMBH. Over the same interval, $\Delta\varepsilon_{\rm in}=\varepsilon_{\rm in}(t_2)-\varepsilon_{\rm in}(t_1)$ is the energy change entering $f_{\rm tide}$ in the Discussion. Both $\varepsilon_{\rm in}$ and $W_{\rm tide}$ are defined per unit reduced mass of the inner binary and have units of $\mathrm{erg\,g^{-1}}$.

\subsection{Dynamical evolution of the warped accretion disc}

\subsubsection{Disc structure}\label{subsec:disc-structure}

We model the accretion disc around $M_1$ as a geometrically thin, nearly Keplerian disc. The disc is represented by a set of nearly circular annuli with different local angular-momentum directions. This description allows the disc to warp and twist as it evolves. We set the inner disc radius to $R_{\rm in}=6R_{\rm g}$, where $R_{\rm g}=GM_1/c^2$ is the gravitational radius. This radius corresponds to the innermost stable circular orbit of a non-spinning Schwarzschild black hole \cite{Bardeen1972}. The outer disc radius $R_{\rm out}$ may be limited by the tidal gravity of $M_2$. The companion can restrict the region of stable circumprimary orbits. Tidal resonances can also inhibit the radial spreading of a gaseous disc \cite{ArtymowiczLubow1994,MirandaLai2015}. From stable, non-self-intersecting orbit families in eccentric binary systems, Pichardo et al. \cite{Pichardo2005} derived an empirical estimate of the circumprimary disc size,
\begin{equation}
	R_{\rm PSA}\simeq 0.733(1-e_{\rm out})^{1.2}\mu^{0.07}R_{\rm Egg,1},
	\label{eq:psa}
\end{equation}
where $\mu=M_2/(M_1+M_2)$ is the companion mass fraction and $e_{\rm out}$ is the eccentricity of the outer orbit. The quantity $R_{\rm Egg,1}$ is the equivalent Roche-lobe radius given by Eggleton \cite{Eggleton1983}, $R_{\rm Egg,1}=0.49a_{\rm out}Q^{2/3}/({0.6Q^{2/3}+\ln(1+Q^{1/3})})$, with $a_{\rm out}$ denoting the outer semimajor axis and $Q={M_1}/{M_2}$ the primary-to-companion mass ratio. Holman and Wiegert \cite{HolmanWiegert1999} independently estimated the critical semimajor axis $a_{\rm crit}$ for long-term stability of circumprimary (S-type) test-particle orbits. For the representative parameters $M_2/M_1=0.5$, $a_{\rm out}=2500R_{\rm g}$, and $e_{\rm out}=0.5$, these prescriptions give $R_{\rm PSA}\simeq325R_{\rm g}$ and $a_{\rm crit}\simeq351R_{\rm g}$, respectively. The adopted value of $a_{\rm out}$ is the midpoint of its prior range; these fiducial estimates motivate the uniform prior $R_{\rm out}\sim\mathcal{U}(300,400)\,R_{\rm g}$, where $\mathcal{U}$ denotes a uniform distribution. These values provide dynamical reference scales. Neither is an exact truncation radius for an inclined, viscous gaseous disc. We therefore treat $R_{\rm out}$ as a free model parameter to be constrained by the observations.

For the vertical structure, we adopt a prescribed radial aspect-ratio profile motivated by the disc models of Lubow and Ogilvie \cite{2017MNRAS.469.4292L}, $h(R)\equiv H(R)/R=h_{\rm out}(R/R_{\rm out})^{1/4}$, where $H(R)$ is the local half-thickness of the disc at annular radius $R$, and $h_{\rm out}$ is the aspect ratio at the outer edge. Given $H(R)$, we prescribe the kinematic viscosity $\nu(R)=\alpha H^2(R)\Omega_K(R)$ and surface density $\Sigma(R)=\dot M (1-\sqrt{R_{\rm in}/R})/[3\pi\nu(R)]$ using the steady $\alpha$-disc relations of Shakura and Sunyaev \cite{1973A&A....24..337S}, where $\alpha=0.01$ is the dimensionless viscosity parameter, $\dot M$ is the mass accretion rate, and $\Omega_K(R)=(GM_1/R^3)^{1/2}$ is the local Keplerian angular frequency. We adopt $\dot M=0.1\,\dot M_{\rm Edd}$, with $\dot M_{\rm Edd}=4\pi GM_1/(\eta\kappa c)$, a radiative efficiency of $\eta=0.1$, and an electron-scattering opacity of $\kappa=0.34\,\mathrm{cm^2\,g^{-1}}$. The inner-boundary factor assumes a vanishing viscous torque at $R_{\rm in}$. The radial profiles of $H$ and $\Sigma$ are held fixed during each dynamical calculation. We evolve only the annular tilt directions and the internal warp torque.

\subsubsection{External tidal torque and warp evolution}

We describe the local disc orientation using the unit angular momentum vector $\boldsymbol{\ell}(R,t)$, where $t$ is time. The tidal perturbation from the outer SMBH drives differential precession of the disc annuli. Internal torques couple adjacent annuli, allowing the disc to develop time-dependent warps and twists. To describe the long-term tidal perturbation, we adopt the doubly averaged quadrupole approximation, averaging over both the local orbital motion of the disc annuli and the orbit of the outer SMBH \cite{Naoz2016,ZanazziLai2017}. The initial unit angular momentum vector of the outer orbit is defined as $\hat{\boldsymbol L}_{\rm out,0} =(\boldsymbol r_{\rm out,0}\times\boldsymbol v_{\rm out,0})/ |\boldsymbol r_{\rm out,0}\times\boldsymbol v_{\rm out,0}|$, where $\boldsymbol r_{\rm out,0}$ and $\boldsymbol v_{\rm out,0}$ are the initial Jacobi relative position and velocity of the outer orbit, respectively. We choose this direction as the global $z$-axis, such that $\hat{\boldsymbol L}_{\rm out,0}=\hat{\boldsymbol z}$. Under this approximation, the quadrupole tidal torque per unit disc area is given by \cite{ZanazziLai2017}
\begin{equation}
	\boldsymbol T_{\rm ext}(R,t)
	=
	\Sigma R^2\Omega_K
	\omega_{\rm tid}(R)
	\left(
	\boldsymbol{\ell}\cdot
	\hat{\boldsymbol L}_{\rm out,0}
	\right)
	\left(
	\boldsymbol{\ell}\times
	\hat{\boldsymbol L}_{\rm out,0}
	\right),
	\label{eq:external_tidal_torque}
\end{equation}
where $\omega_{\rm tid}(R)= 3GM_2(1-e_{\rm out,0}^{2})^{-3/2}/ (4a_{\rm out,0}^{3}\Omega_K(R))$ is the characteristic tidal precession frequency \cite{Rawiraswattana2016,Naoz2016}. For each model realisation, the initial outer orbital elements $a_{\rm out,0}$ and $e_{\rm out,0}$ and the initial angular momentum direction $\hat{\boldsymbol L}_{\rm out,0}$ are held fixed when evaluating the tidal torque. The outer orbit is nevertheless evolved as part of the direct three-body integration.

For $\alpha\lesssim H/R$, warp disturbances propagate mainly as bending waves \cite{PapaloizouLin1995,FoucartLai2014}. We therefore adopt the linear bending-wave equations to describe the coupling between neighbouring disc annuli \cite{LubowOgilvie2000,Lubow2002}. The evolution of the local disc angular momentum direction is governed by
\begin{equation}
	\Sigma R^2\Omega_K
	\frac{\partial\boldsymbol{\ell}}{\partial t}
	=
	\frac{1}{R}
	\frac{\partial\boldsymbol{\mathcal G}}{\partial R}
	+
	\boldsymbol T_{\rm ext},
	\label{eq:warp-evolution}
\end{equation}
where $\boldsymbol{\mathcal G}(R,t)$ is the internal bending torque. The first term on the right-hand side describes the radial exchange of angular momentum, while the second represents the external tidal torque. In the Keplerian limit, the internal bending torque evolves as \cite{LubowOgilvie2000,FoucartLai2014}
\begin{equation}
	\frac{\partial\boldsymbol{\mathcal G}}{\partial t}
	+
	\alpha\Omega_K\boldsymbol{\mathcal G}
	=
	\frac{\Sigma H^2R^3\Omega_K^3}{4}
	\frac{\partial\boldsymbol{\ell}}{\partial R}.
	\label{eq:internal-bending-torque}
\end{equation}
The radial gradient of $\boldsymbol{\ell}$ drives the internal bending torque, while the term $\alpha\Omega_K\boldsymbol{\mathcal G}$ accounts for viscous damping. Equations~(\ref{eq:warp-evolution}) and~(\ref{eq:internal-bending-torque}) describe the coupled evolution of the disc under external tidal forcing and internal bending-wave propagation. Since the disc eccentricity is not evolved independently, the model does not include the full inclination--eccentricity coupling associated with disc Kozai--Lidov oscillations.

To solve the warp evolution equations numerically, we divide the disc into 192 annuli logarithmically spaced between $R_{\rm in}$ and $R_{\rm out}$, all with the same initial orientation. The internal bending torque is initially set to zero, with zero-torque conditions imposed at both disc boundaries. We discretise Equations~(\ref{eq:warp-evolution}) and~(\ref{eq:internal-bending-torque}) using a finite-volume method and solve the internal bending-wave coupling with the implicit Crank--Nicolson scheme \cite{CrankNicolson1947}. External tidal precession and viscous damping are incorporated through symmetric Strang operator splitting \cite{Strang1968}. The maximum integration time step and the regular output interval are $0.002\,{\rm yr}$ and $0.005\,{\rm yr}$, respectively, in the source frame. We normalise the angular momentum vectors at the output times and apply cubic-spline interpolation in time and linear interpolation in $\ln R$. The interpolated vectors are renormalised to reconstruct the unit normal to the local disc annular plane, $\hat{\boldsymbol{\ell}}(R,t)$, at arbitrary radii and times within the simulated domain. This is subsequently used to identify disc-crossing events.

\subsection{Disc-crossing events and X-ray emission}
\label{sec:disc-crossing-emission}

\subsubsection{Disc-crossing geometry}

Motivated by the geometric description of interactions between extreme mass-ratio inspirals and warped discs in Chen et al.\ \cite{2026arXiv260524905C}, we combine the sBH's orbit with the evolving warped-disc structure. We identify disc-midplane crossings by solving
\begin{equation}
	F(t)=\hat{\boldsymbol r}_{\rm in}(t)\cdot
	\hat{\boldsymbol\ell}[r(t),t]=0,
	\label{eq:disc-crossing-condition}
\end{equation}
where $F(t)$ is the dimensionless disc-crossing function, $r(t)=|\boldsymbol r_{\rm in}(t)|$ is the instantaneous separation between the sBH and the central SMBH, $\hat{\boldsymbol r}_{\rm in}=\boldsymbol r_{\rm in}/r$ is the corresponding unit vector, and $\hat{\boldsymbol\ell}[r(t),t]$ is the unit normal to the disc annular plane at radius $R=r(t)$. We locate sign-changing roots numerically to obtain the crossing times $t_n$ and radii $R_n=r(t_n)$. Only crossings satisfying $R_{\rm in}\leq R_n\leq R_{\rm out}$ are retained.

Following our previous sBH--disc collision model \cite{2026arXiv260819796W}, we write the relative velocity between the sBH and the local disc gas as $\boldsymbol v_{\rm rel}=\boldsymbol v_{\rm in}-\boldsymbol v_{\rm gas}$, where $\boldsymbol v_{\rm in}$ is obtained from the three-body integration in Section~\ref{subsec:three-body-orbital}. Here, $v_{\rm rel}=|\boldsymbol v_{\rm rel}|$ is the relative speed. The local gas velocity is given by $\boldsymbol v_{\rm gas} =v_{\rm K}(\hat{\boldsymbol\ell}\times \hat{\boldsymbol r}_{\rm in})/ |\hat{\boldsymbol\ell}\times \hat{\boldsymbol r}_{\rm in}|$, where $v_{\rm K}=(GM_1/R)^{1/2}$ is the local Keplerian orbital speed. Thus the gas velocity follows the instantaneous orientation of the local disc annulus. Because the disc warps and twists with radius and time, we describe its midplane using the implicit function $g(\boldsymbol r_{\rm in},t)=\boldsymbol r_{\rm in}\cdot\hat{\boldsymbol\ell}(r,t)$, with $r=|\boldsymbol r_{\rm in}|$. Its spatial gradient is $\nabla g=\hat{\boldsymbol\ell} +(\boldsymbol r_{\rm in}\cdot \partial_R\hat{\boldsymbol\ell}) \hat{\boldsymbol r}_{\rm in}$. The effective normal crossing speed relative to the moving disc surface is then $v_\perp=r|\dot F(t)|/|\nabla g|$, where $\dot F$ is the total time derivative of the crossing function along the satellite's trajectory. This quantity is evaluated at each disc-crossing time and accounts for both temporal disc motion and radial warp gradients. The corresponding effective column density is $\Sigma_{\rm eff}=\Sigma(R)v_{\rm rel}/v_\perp$, where $\Sigma(R)$ is the local disc surface density. This expression accounts for the crossing geometry and the satellite's motion relative to the local disc gas.

\subsubsection{Collision energetics and radiation}

Using the dynamical-drag estimate \cite{2026arXiv260819796W}, we calculate the X-ray energy assigned to the $n$th crossing as
\begin{equation}
	E_{{\rm X},n}=\epsilon_{\rm X}E_{{\rm dep},n}
	\simeq 4\pi\epsilon_{\rm X}\ln\Lambda
	\frac{G^2m_{\rm sBH}^{2}\Sigma_{{\rm eff},n}}
	{v_{{\rm rel},n}^{2}},
	\label{eq:xray-energy}
\end{equation}
where the subscript $n$ denotes quantities evaluated at the $n$th crossing, $E_{{\rm dep},n}$ is the deposited energy, $\ln\Lambda$ is the Coulomb logarithm, and $\epsilon_{\rm X}$ is the fraction assigned to X-ray emission. We adopt $\ln\Lambda=11$ and $\epsilon_{\rm X}=0.1$. The energy-injection time is estimated as $t_{{\rm inj},n}=2H_n/v_{\perp,n}$, where $H_n=H(R_n)$ is the local disc semi-thickness. The characteristic photon-escape time is $t_{{\rm ej},n}= [\kappa M_{{\rm ej},n}/(4\pi c v_{{\rm rel},n})]^{1/2}$, where $\kappa=0.34\,{\rm cm^2\,g^{-1}}$ is the adopted electron-scattering opacity. The ejecta mass is estimated as $M_{{\rm ej},n}=\pi R_{{\rm B},n}^{2}\Sigma_{{\rm eff},n}$, with the gravitational-focusing radius $R_{{\rm B},n}=2Gm_{\rm sBH}/v_{{\rm rel},n}^{2}$. We approximate the ejecta expansion speed by the relative velocity, $v_{{\rm ej},n}=v_{{\rm rel},n}$ \cite{2026arXiv260819796W}.

The energy $E_{{\rm X},n}$ specifies the total X-ray output of an individual crossing, but not its time profile. We therefore adopt a simplified radiative response. Energy injection begins at the geometric crossing time $t_n$ and proceeds at a constant rate for $t_{{\rm inj},n}$. The injected energy escapes on the fixed exponential timescale $t_{{\rm ej},n}$. This prescription is motivated by one-zone photon-escape approximations (e.g., \cite{Becker2003,VurmPoutanen2009}). The constant injection rate and escape timescale are additional assumptions of the present model. The normalised response $\Psi_n$ to the $n$-th crossing is
\begin{equation}
\Psi_n(\Delta t)=
\begin{cases}
0, & \Delta t<0,\\[4pt]
\displaystyle\frac{1-\exp(-\Delta t/t_{{\rm ej},n})}{t_{{\rm inj},n}}, &0\leq\Delta t\leq t_{{\rm inj},n},\\[4pt]
\displaystyle\frac{1-\exp(-t_{{\rm inj},n}/t_{{\rm ej},n})}{t_{{\rm inj},n}}\times\exp\!\left[-\frac{\Delta t-t_{{\rm inj},n}}{t_{{\rm ej},n}}\right], &\Delta t>t_{{\rm inj},n}.
\end{cases}
\label{eq:radiative-response}
\end{equation}
Here, $\Delta t=t-t_n$ is the time since the $n$-th crossing. The response satisfies $\int_0^\infty\Psi_n(\Delta t)\,{\rm d}\Delta t=1$. Consequently, the time-integrated luminosity of the $n$-th flare equals $E_{{\rm X},n}$. Summing the responses of all crossings gives the model X-ray luminosity,
\begin{equation}
	L_{\rm X}(t)=\sum_n E_{{\rm X},n}\Psi_n(t-t_n).
	\label{eq:total-xray-lightcurve}
\end{equation}
We evaluate this expression on a time grid in the source frame. We then find local maxima in the total light curve and associate resolvable maxima with individual crossings. This yields the model peak luminosities $L_{{\rm peak},n}$ and peak times $t_{{\rm peak},n}$. For each peak, we numerically determine the two half-maximum times $t_-$ and $t_+$ from the total light curve $L_{\rm X}(t)$ within the interval bounded by the adjacent local minima. The observer-frame FWHM is given by $\mathrm{FWHM}_{\rm obs}=(1+z)(t_+-t_-)$.

The geometric crossing times $t_n$ need not coincide with the X-ray peak times, because energy injection, photon escape, and overlapping responses can shift the maxima. We therefore define the QPE recurrence intervals using successive model X-ray peaks rather than successive geometric crossings. For Ansky, the intervals in the observer frame are $P_n^{\rm obs}=(1+z)\left(t_{{\rm peak},n+1}-t_{{\rm peak},n}\right)$, where the peak times on the right-hand side are measured in the source frame. The resulting peak luminosities and recurrence intervals are compared with the Ansky observations.

\subsection{Bayesian parameter inference}\label{subsec:bayesian-inference}

The accretion disc is discretised into 192 concentric radial rings. The prior distributions and fixed values of the model parameters are listed in Extended Data Table~\ref{etab2}. The prior range for the inner-orbit eccentricity $e_{\rm in}$ is $0.01\leq e_{\rm in}\leq0.5$, motivated by previous QPE disc-crossing models \cite{2023A&A...675A.100F,2025ApJ...992..120C}. The mutual inclination between the inner orbit and the disc is allowed to vary from $15^\circ$ to $90^\circ$, covering both low-inclination and nearly perpendicular crossing configurations \cite{2026ApJ..1006L..50L}. The prior range for the outer-orbit eccentricity is guided by studies of the eccentric Kozai--Lidov mechanism in hierarchical systems containing SMBH binaries \cite{2015MNRAS.451.1341L}. The prior range of the disc outer radius $R_{\rm out}$ is motivated by the characteristic tidal-truncation and orbital-stability scales discussed in Section~\ref{subsec:disc-structure}. We adopt a uniform prior for the disc aspect ratio at the outer edge, $h_{\rm out}\sim\mathcal{U}(0.045,0.055)$. This range is centred on the fiducial aspect ratio $h=H/R=0.05$ adopted by Wang et al.\ \cite{2026arXiv260819796W}. The masses of the central SMBH and sBHs are fixed at $ M_1=5\times10^6\,M_\odot$ and $m=2\times10^4\,M_\odot$, respectively. The central SMBH mass follows the fiducial value adopted by Guo et al.\ \cite{2026ApJ..1000L..57G}. The mass ratio of the outer companion to the central black hole is fixed at $q={M_2}/{M_1}=0.5$. The parameter inference uses the 28 adopted recurrence intervals listed in Extended Data Table~\ref{etab1}.

For a given physical parameter vector $\boldsymbol{\theta}$, the dynamical model predicts the peak times $t_{{\rm peak},j}(\boldsymbol{\theta})$ of individual disc-crossing events. The corresponding model epochs in the observer's frame are $T_j^{\rm mod}(\boldsymbol{\theta},\Delta T)=T_0+\Delta T+(1+z)t_{{\rm peak},j}(\boldsymbol{\theta})$, where $t_{{\rm peak},j}(\boldsymbol{\theta})$ is the source-frame time of the $j$-th eruption peak. We adopt $T_0=60000$ days as the fixed reference epoch in MJD. The global time offset $\Delta T$ has a uniform prior on $[0,400]$ days. Thus, the initial epoch $T_{\rm init}$ of each model realisation is $T_{\rm init}=T_0+\Delta T$. For each trial value of $\Delta T$, the shifted model peak sequence is matched to the observed time coverage. The corresponding model recurrence intervals are then selected. We construct a multivariate Gaussian timing likelihood, $\mathcal{L}_{\rm timing}$, whose logarithm is
\begin{equation}
\begin{aligned}
\ln\mathcal{L}_{\rm timing}(\boldsymbol{\theta},\Delta T)
={}&-\frac{1}{2}\Big[
\boldsymbol{\delta}^{\mathsf T}C^{-1}\boldsymbol{\delta}+\ln|C|+28\ln(2\pi)\Big],
\end{aligned}
\label{eq:inference-timing-likelihood}
\end{equation}
where $\boldsymbol{\delta}=\boldsymbol{d}^{\rm obs}-\boldsymbol{d}^{\rm mod}$ is the residual vector, and $\boldsymbol{d}^{\rm obs}$ and $\boldsymbol{d}^{\rm mod}$ denote the observed and model recurrence-interval vectors, respectively. The covariance matrix $C$ is estimated through joint Monte Carlo sampling of the eruption peak times. For each realisation, the peak times are drawn from their statistical uncertainty distributions. An additional zero-mean Gaussian perturbation with a standard deviation of 0.1 days is applied to each peak time. All selected recurrence intervals are calculated from the same set of sampled peak times. The covariance matrix is then estimated from their joint distribution. This procedure accounts for correlations between intervals that share a common peak time. Only the observed recurrence intervals are used to constrain the model parameters. The peak X-ray luminosities and FWHMs are not included in the likelihood and are retained as additional tests of the model predictions.

We marginalise over the global time offset $\Delta T$ to obtain the timing target function:
\begin{equation}
\mathcal{T}(\boldsymbol{\theta})
=\int_{0\,\mathrm{d}}^{400\,\mathrm{d}}
p(\Delta T)\,
\mathcal{L}_{\rm timing}(\boldsymbol{\theta},\Delta T)
\,\mathrm{d}\Delta T.
\label{eq:inference-marginal-timing-target}
\end{equation}
Here, $p(\Delta T)$ is the normalised prior density of the global time offset, and $\mathcal{T}$ is the marginalised timing target. The posterior distribution of the physical parameters is therefore $p(\boldsymbol{\theta}\mid\mathcal{D})\propto p(\boldsymbol{\theta})\,\mathcal{T}(\boldsymbol{\theta})$, where $\mathcal{D}$ denotes the observed timing data and $p(\boldsymbol{\theta})$ is the prior distribution of the physical parameters. We sample the posterior distribution using MCMC, implemented in the Python package \texttt{emcee} \cite{2013PASP..125..306F}. Figure~\ref{fig1} shows the posterior predictive distributions. Extended Data Figures~\ref{Efig2} and \ref{Efig3} show the temporal evolution of ten randomly selected representative model realisations and their disc-crossing properties, respectively. Extended Data Figure~\ref{Efig5} presents the marginal posterior distributions obtained from all retained MCMC samples. Each parameter is summarised by its posterior median and 16th and 84th percentiles.

\bmhead{Data availability}
The NICER observations used in this study are publicly available through the NICER archive at the High Energy Astrophysics Science Archive Research Center (HEASARC). The seven XMM-Newton observations are available through the XMM-Newton Science Archive under ObsIDs 0935191401--0935191601 and 0964540101--0964540401. The Swift/XRT light curves were obtained from the LSXPS catalogue. The measured QPE properties, including the recurrence intervals used in the timing analysis, are listed in Extended Data Table~\ref{etab1}. The processed X-ray light curves, posterior samples of the model parameters, and data underlying the figures are available from the corresponding author upon reasonable request.

\bmhead{Code availability}
Data reduction and X-ray spectral analysis were performed using the publicly available software described in the Methods. The custom numerical modelling and analysis codes used in this study are available from the corresponding author upon reasonable request.

\bmhead{Acknowledgements}
We thank Hanlun Lei, Ya-Ping Li, and Bei You for helpful discussions and valuable comments. We are grateful to the NICER team for providing high-quality X-ray observations used in this work. This work made use of data supplied by the UK Swift Science Data Centre at the University of Leicester. This work is based on observations obtained with XMM-Newton, a European Space Agency (ESA) science mission with instruments and contributions directly funded by ESA Member States and the National Aeronautics and Space Administration (NASA). This work was supported by the National Natural Science Foundation of China (Grant Nos. 12690063, 12494572, 12221003, and 12603074).

\bmhead{Author contributions}
NW implemented the model, performed the numerical simulations, analysed the observational data, and wrote the initial draft of the manuscript. TL proposed the idea, supervised the project, and organised the research design and the writing of the manuscript. YQQ contributed to the research design and provided support for the modelling of disc warp evolution and three-body dynamics. JTX contributed to discussions on the conception of the study. All authors discussed the results and commented on the manuscript.

\bmhead{Competing interests}
The authors declare no competing interests.

\bibliography{sn-bibliography,ansky-references}

\clearpage

\begingroup

\small
\renewcommand{\tablename}{Extended Data Table}
\renewcommand{\thetable}{1}
\renewcommand{\theHtable}{extendeddata.1}
\setlength{\tabcolsep}{3pt}
\renewcommand{\arraystretch}{1.10}
\begin{longtable}{@{}ccccc@{}}
	\caption{Peak times, luminosities, FWHMs, and recurrence intervals of Ansky QPEs in 2024--2026.}
	\label{etab1}\\
	\toprule
	Flare No. & $t_{\rm peak}$ & $L_{\rm peak}$ & FWHM & $\Delta t_{\rm peak}$ \\
	& (MJD) & ($10^{43}\,\mathrm{erg\,s^{-1}}$) & (days) & (days) \\
	\midrule
	\endfirsthead
	\toprule
	Flare No. & $t_{\rm peak}$ & $L_{\rm peak}$ & FWHM & $\Delta t_{\rm peak}$ \\
	& (MJD) & ($10^{43}\,\mathrm{erg\,s^{-1}}$) & (days) & (days) \\
	\midrule
	\endhead
	\midrule
	\multicolumn{5}{r}{\textit{Continued on next page}}\\
	\endfoot
	\bottomrule
	\endlastfoot

	\addlinespace[2pt]
	1 & $60452.6481_{-0.1012}^{+0.1017}$ & $1.98_{-0.69}^{+1.00}$ & $0.345_{-0.051}^{+0.015}$ & \ldots \\
	2 & $60459.1075_{-0.1001}^{+0.1001}$ & $2.414_{-0.073}^{+0.299}$ & $0.518_{-0.027}^{+0.026}$ & $6.4591_{-0.1427}^{+0.1424}$ \\
	3 & $60463.6240_{-0.1000}^{+0.1000}$ & $2.147_{-0.146}^{+0.080}$ & $0.424_{-0.019}^{+0.022}$ & $4.5165_{-0.1415}^{+0.1415}$ \\
	4 & $60468.1887_{-0.1000}^{+0.1000}$ & $1.379_{-0.196}^{+0.036}$ & $0.3929_{-0.0091}^{+0.0516}$ & $4.5647_{-0.1415}^{+0.1415}$ \\
	5 & $60472.6608_{-0.1000}^{+0.1000}$ & $1.257_{-0.060}^{+0.031}$ & $0.407_{-0.016}^{+0.022}$ & $4.4722_{-0.1415}^{+0.1415}$ \\
	6 & $60483.5786_{-0.1000}^{+0.1000}$ & $2.454_{-0.194}^{+0.061}$ & $0.572_{-0.079}^{+0.172}$ & \ldots \\
	7 & $60488.0295_{-0.1000}^{+0.1000}$ & $1.84_{-0.52}^{+0.18}$ & $0.385_{-0.019}^{+0.077}$ & $4.4509_{-0.1415}^{+0.1415}$ \\
	8 & $60492.5622_{-0.1000}^{+0.1000}$ & $1.502_{-0.241}^{+0.062}$ & $0.3550_{-0.0062}^{+0.0232}$ & $4.5327_{-0.1414}^{+0.1414}$ \\
	9 & $60497.2662_{-0.1000}^{+0.1000}$ & $1.22_{-0.18}^{+0.11}$ & $0.371_{-0.012}^{+0.045}$ & $4.7040_{-0.1414}^{+0.1414}$ \\
	10 & $60501.9001_{-0.1001}^{+0.1001}$ & $1.80_{-0.23}^{+0.30}$ & $0.403_{-0.042}^{+0.049}$ & $4.6339_{-0.1415}^{+0.1415}$ \\
	11 & $60506.7711_{-0.1071}^{+0.1070}$ & $3.58_{-0.39}^{+0.38}$ & $0.702_{-0.063}^{+0.090}$ & $4.8710_{-0.1465}^{+0.1468}$ \\
	\midrule
	
	\addlinespace[2pt]
	12 & $60709.3652_{-0.1000}^{+0.1000}$ & $3.952_{-0.264}^{+0.066}$ & $0.7868_{-0.0081}^{+0.0302}$ & \ldots \\
	13 & $60719.1695_{-0.1001}^{+0.1001}$ & $4.17_{-0.22}^{+0.28}$ & $0.7553_{-0.0112}^{+0.0080}$ & $9.8044_{-0.1416}^{+0.1416}$ \\
	14 & $60729.2939_{-0.1000}^{+0.1000}$ & $4.39_{-0.14}^{+0.12}$ & $0.7210_{-0.0071}^{+0.0085}$ & $10.1244_{-0.1415}^{+0.1415}$ \\
	15 & $60739.3282_{-0.1000}^{+0.1000}$ & $4.574_{-0.102}^{+0.087}$ & $0.705_{-0.048}^{+0.018}$ & $10.0342_{-0.1415}^{+0.1415}$ \\
	16 & $60749.8910_{-0.1000}^{+0.1000}$ & $4.84_{-0.24}^{+0.38}$ & $0.781_{-0.016}^{+0.011}$ & $10.5630_{-0.1415}^{+0.1415}$ \\
	17 & $60760.4367_{-0.1000}^{+0.1000}$ & $4.413_{-0.159}^{+0.065}$ & $0.7179_{-0.0120}^{+0.0039}$ & $10.5457_{-0.1415}^{+0.1415}$ \\
	18 & $60770.5478_{-0.1001}^{+0.1001}$ & $4.29_{-0.15}^{+0.21}$ & $0.7192_{-0.0184}^{+0.0083}$ & $10.1110_{-0.1415}^{+0.1415}$ \\
	19 & $60780.9948_{-0.1000}^{+0.1000}$ & $4.39_{-0.25}^{+0.15}$ & $0.702_{-0.020}^{+0.040}$ & $10.4472_{-0.1415}^{+0.1415}$ \\
	20 & $60791.3947_{-0.1000}^{+0.1000}$ & $4.052_{-0.167}^{+0.058}$ & $0.974_{-0.014}^{+0.027}$ & $10.3998_{-0.1415}^{+0.1415}$ \\
	21 & $60802.2445_{-0.1000}^{+0.1000}$ & $4.078_{-0.146}^{+0.085}$ & $0.8961_{-0.0085}^{+0.0123}$ & $10.8499_{-0.1415}^{+0.1415}$ \\
	22 & $60813.0021_{-0.1001}^{+0.1001}$ & $4.55_{-0.49}^{+0.46}$ & $0.796_{-0.063}^{+0.033}$ & $10.7576_{-0.1415}^{+0.1415}$ \\
	23 & $60824.2289_{-0.1000}^{+0.1000}$ & $3.983_{-0.057}^{+0.028}$ & $0.837_{-0.014}^{+0.019}$ & $11.2268_{-0.1415}^{+0.1415}$ \\
	24 & $60835.2652_{-0.1003}^{+0.1004}$ & $3.32_{-0.29}^{+0.16}$ & $1.25_{-0.12}^{+0.36}$ & $11.0363_{-0.1417}^{+0.1417}$ \\
	25 & $60846.8300_{-0.1000}^{+0.1000}$ & $3.09_{-0.23}^{+0.24}$ & $0.498_{-0.119}^{+0.163}$ & $11.5648_{-0.1417}^{+0.1417}$ \\
	26 & $60857.7800_{-0.1000}^{+0.1000}$ & $3.68_{-0.63}^{+0.65}$ & $0.517_{-0.099}^{+0.178}$ & $10.9500_{-0.1414}^{+0.1414}$ \\
	27 & $60869.5256_{-0.1000}^{+0.1000}$ & $3.730_{-0.103}^{+0.088}$ & $0.97_{-0.18}^{+0.53}$ & $11.7456_{-0.1414}^{+0.1414}$ \\
	28 & $60881.6454_{-0.1000}^{+0.1000}$ & $3.635_{-0.069}^{+0.061}$ & $0.82_{-0.19}^{+0.45}$ & $12.1199_{-0.1414}^{+0.1414}$ \\
	29 & $60894.4147_{-0.1072}^{+0.1071}$ & $2.36_{-0.15}^{+0.13}$ & $1.39_{-0.11}^{+0.13}$ & $12.7693_{-0.1466}^{+0.1465}$ \\
	30 & $60906.7144_{-0.1153}^{+0.1399}$ & $2.68_{-0.21}^{+0.23}$ & $1.24_{-0.48}^{+1.13}$ & $12.3021_{-0.1573}^{+0.1785}$ \\
	31 & $61024.8300_{-0.1000}^{+0.1000}$ & $2.16_{-0.69}^{+0.70}$ & $0.435_{-0.079}^{+0.196}$ & \ldots \\
	32 & $61038.3171_{-0.1165}^{+0.1170}$ & $2.69_{-0.45}^{+0.47}$ & $0.863_{-0.083}^{+0.093}$ & $13.4871_{-0.1534}^{+0.1539}$ \\
	33 & $61067.4800_{-0.1000}^{+0.1000}$ & $1.326_{-0.097}^{+0.098}$ & $1.614_{-0.423}^{+0.629}$ & \ldots \\
\end{longtable}
\par\medskip
\noindent\footnotesize\textit{Notes.} Flare numbers enumerate the listed eruptions in chronological order and do not indicate a continuous orbital cycle count. The table lists 33 eruptions; only the 28 numerical entries in $\Delta t_{\rm peak}$ are used in the timing likelihood. Ellipses denote intervals excluded because of observational gaps or the start of an observed sequence.
\par\medskip

\par
\endgroup

\clearpage

\begingroup
\renewcommand{\tablename}{Extended Data Table}
\renewcommand{\thetable}{2}
\renewcommand{\theHtable}{extendeddata.2}
\begin{longtable}{@{}
		>{\raggedright\arraybackslash}p{0.46\textwidth}
		>{\raggedright\arraybackslash}p{0.18\textwidth}
		>{\raggedright\arraybackslash}
		p{\dimexpr0.36\textwidth-4\tabcolsep\relax}
		@{}}
	
	\caption{Model parameters, priors, and fixed values}
	\label{etab2}\\
	\toprule
	Parameter & Symbol & Prior / Fixed value \\
	\midrule
	\endfirsthead
	
	\caption[]{Model parameters, priors, and fixed values (continued)}\\
	\toprule
	Parameter & Symbol & Prior / Fixed value \\
	\midrule
	\endhead
	
	\midrule
	\multicolumn{3}{r@{}}{\textit{Continued on next page}}\\
	\endfoot
	
	\bottomrule
	\endlastfoot
	
	\multicolumn{3}{l}{\textit{Mass parameters}}\\
	
	Central SMBH mass
	& $M_1$
	& $5\times10^6\,M_\odot$ \\
	
	sBH mass
	& $m_{\rm sBH}$
	& $2\times10^4\,M_\odot$ \\
	
	Outer companion SMBH mass
	& $M_2$
	& $2.5\times10^6\,M_\odot$ \\
	
	Outer-to-primary mass ratio
	& $q$
	& $0.5$ \\
	
	\midrule
	\multicolumn{3}{l}{\textit{Inner orbital parameters}}\\
	
	Initial Keplerian orbital period\textsuperscript{*}
	& $P_{\rm in,0}$
	& $\mathcal{U}(9,13)\,\mathrm{days}$ \\
	
	Initial eccentricity\textsuperscript{*}
	& $e_{\rm in,0}$
	& $\mathcal{U}(0.01,0.50)$ \\
	
	Periapsis argument from the disc intersection\textsuperscript{*}
	& $\omega_{\rm in,d,0}$
	& $\mathcal{U}_{\rm circ}(0,360)$ \\
	
	Disc-plane ascending-intersection azimuth\textsuperscript{*}
	& $\phi_0$
	& $\mathcal{U}_{\rm circ}(0,360)$ \\
	
	Initial orbit--disc mutual inclination\textsuperscript{*}
	& $i_{\rm in,d,0}$
	& $\mathcal{U}_{\cos}(15,90)$ \\
	
	Initial mean anomaly\textsuperscript{*}
	& $M_{\rm in,0}$
	& $\mathcal{U}_{\rm circ}(0,360)$ \\
	
	\midrule
	\multicolumn{3}{l}{\textit{Outer orbital parameters}}\\
	
	Initial Jacobi semimajor axis\textsuperscript{*}
	& $a_{\rm out}$
	& $\mathcal{U}(2000,3000)\,R_{\rm g}$ \\
	
	Initial eccentricity\textsuperscript{*}
	& $e_{\rm out}$
	& $\mathcal{U}(0.10,0.70)$ \\
	
	Relative longitude of periapsis\textsuperscript
	& $\varpi_{\rm out,rel}$
	& $(-\Omega_{\rm disc,0})\bmod360^\circ$ \\
	
	Initial mean anomaly\textsuperscript{*}
	& $M_{\rm out,0}$
	& $\mathcal{U}_{\rm circ}(0,360)$ \\
	
	\midrule
	\multicolumn{3}{l}{\textit{Accretion disc parameters}}\\
	
	Inner radius
	& $R_{\rm in}$
	& $6\,R_{\rm g}$ \\
	
	Outer radius\textsuperscript{*}
	& $R_{\rm out}$
	& $\mathcal{U}(300,400)\,R_{\rm g}$ \\
	
	Initial inclination to the outer orbital plane\textsuperscript{*}
	& $I_{\rm disc,0}$
	& $\mathcal{U}_{\cos}(0,90)$ \\
	
	Initial longitude of ascending node\textsuperscript{*}
	& $\Omega_{\rm disc,0}$
	& $\mathcal{U}_{\rm circ}(0,360)$ \\
	
	Outer-edge aspect ratio\textsuperscript{*}
	& $h_{\rm out}$
	& $\mathcal{U}(0.045,0.055)$ \\

\end{longtable}
\endgroup

\par\medskip
\footnotesize
\noindent
\textit{Notes.} Asterisks mark the 13 independently sampled physical parameters; unmarked numerical entries are fixed values. $\varpi_{\rm out,rel}=(-\Omega_{\rm disc,0})\bmod360^\circ$ is derived rather than independently sampled. $\mathcal{U}$ denotes a uniform distribution; $\mathcal{U}_{\rm circ}$ denotes a uniform distribution on $[0,360^\circ)$ with periodic boundaries; and $\mathcal{U}_{\cos}(i_{\min},i_{\max})$ denotes a distribution uniform in $\cos i$ over the inclination range $[i_{\min},i_{\max}]$.

\begin{figure}[p]
	\centering
	\renewcommand{\thefigure}{1}
	\renewcommand{\theHfigure}{extendeddata.1}
	\renewcommand{\figurename}{Extended Data Figure}
	\includegraphics[width=1\textwidth]{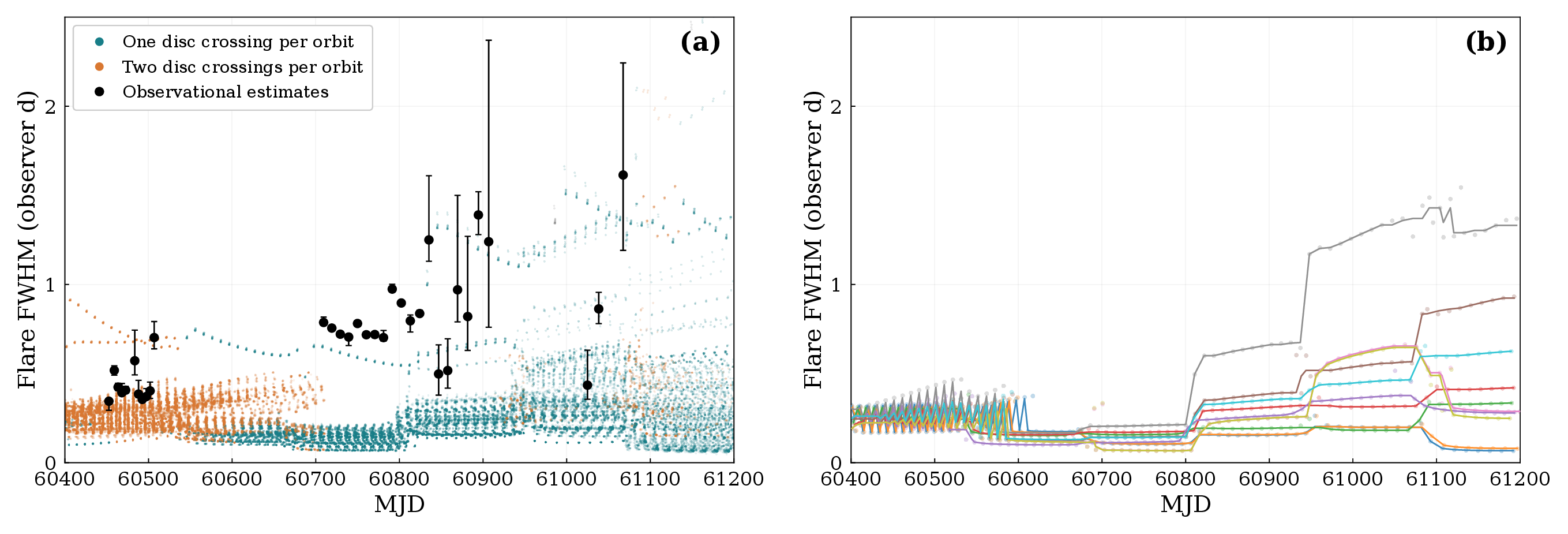}
	\caption{Evolution of the X-ray flare full width at half-maximum (FWHM) in Ansky. Panel (a): Observational estimates and predictions from 1000 randomly selected model realisations. Teal and orange points indicate one and two disc crossings per orbit, respectively; black points with error bars show the observations. Panel (b): Predictions from ten randomly selected model realisations. Different colours distinguish the realisations. Points mark individual flares, and solid curves show running medians over five consecutive flares. All FWHMs are expressed in the observer frame, with model predictions constrained by recurrence timing and observed FWHMs excluded from the likelihood.}
	\label{Efig1}
	\addtocounter{figure}{-1}
\end{figure}

\begin{figure}[p]
	\centering
	\renewcommand{\thefigure}{2}
	\renewcommand{\theHfigure}{extendeddata.2}
	\renewcommand{\figurename}{Extended Data Figure}
	\includegraphics[width=1\textwidth]{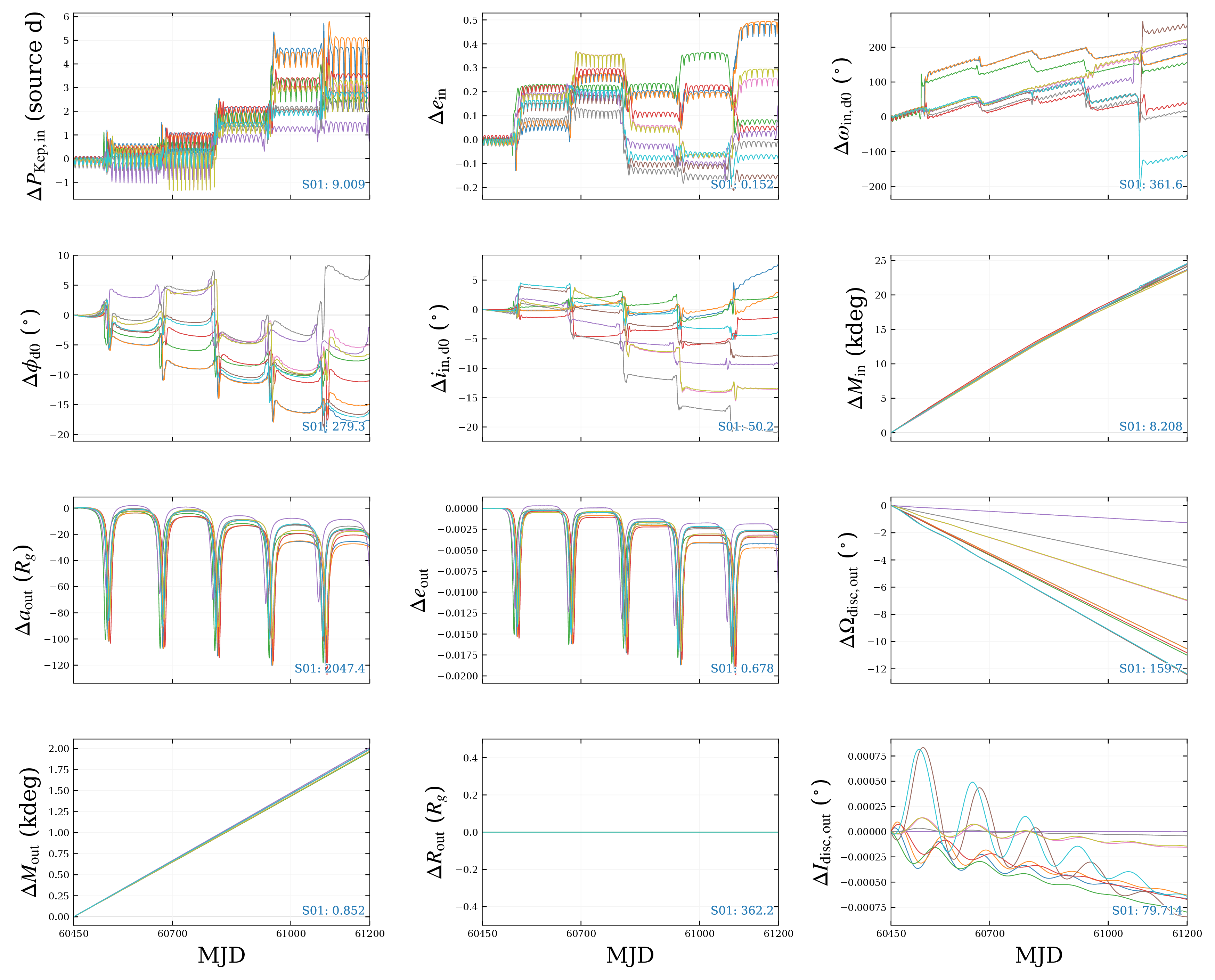}
	\caption{Orbital and disc evolution for ten randomly selected model realisations. Different colours distinguish the realisations. The curves show changes in the orbital elements and disc properties relative to their values at MJD 60450. The blue annotations labelled S01 in the lower-right corner of each panel give the corresponding reference values for the blue realisation.}
	\label{Efig2}
	\addtocounter{figure}{-1}
\end{figure}

\begin{figure}[p]
	\centering
	\renewcommand{\thefigure}{3}
	\renewcommand{\theHfigure}{extendeddata.3}
	\renewcommand{\figurename}{Extended Data Figure}
	\includegraphics[width=1\textwidth]{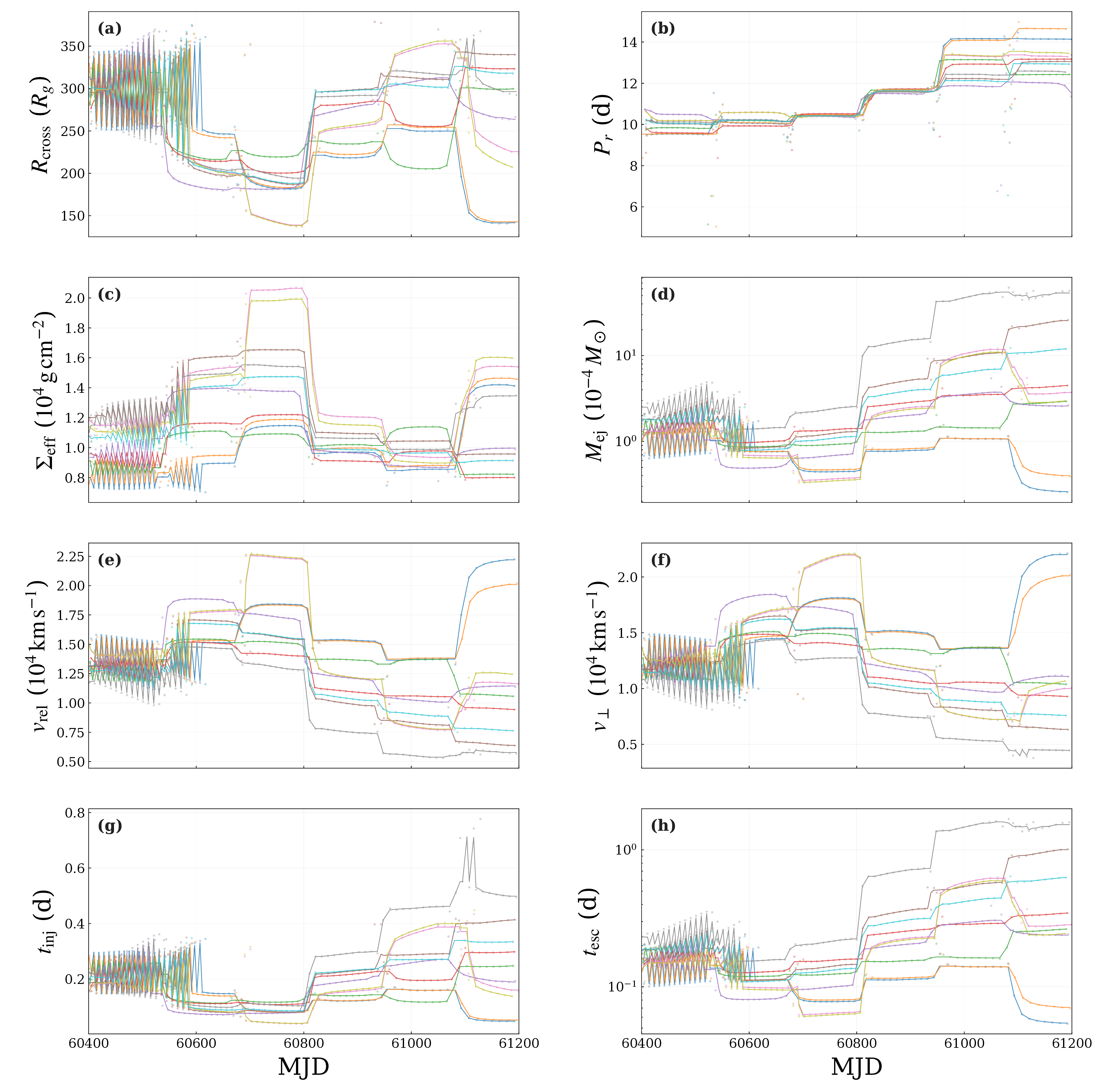}
	\caption{Evolution of disc-crossing properties for ten representative model realisations. Panels show (a) crossing radius, $R_{\rm cross}$; (b) radial period, $P_{\rm r}$; (c) effective column density, $\Sigma_{\rm eff}$; (d) ejecta mass, $M_{\rm ej}$; (e) relative speed, $v_{\rm rel}$; (f) speed normal to the disc surface, $v_\perp$; (g) observer-frame energy-injection timescale, $t_{\rm inj}$; and (h) photon-escape timescale, $t_{\rm esc}=(1+z)t_{{\rm ej},n}$. The period in panel (b) and the timescales in panels (g) and (h) are expressed in observer-frame days. Different colours distinguish the realisations. Points mark individual crossings, and solid curves show running medians over five consecutive points.}
	\label{Efig3}
	\addtocounter{figure}{-1}
\end{figure}

\begin{figure}[p]
	\centering
	\renewcommand{\thefigure}{4}
	\renewcommand{\theHfigure}{extendeddata.4}
	\renewcommand{\figurename}{Extended Data Figure}
	\includegraphics[width=1\textwidth]{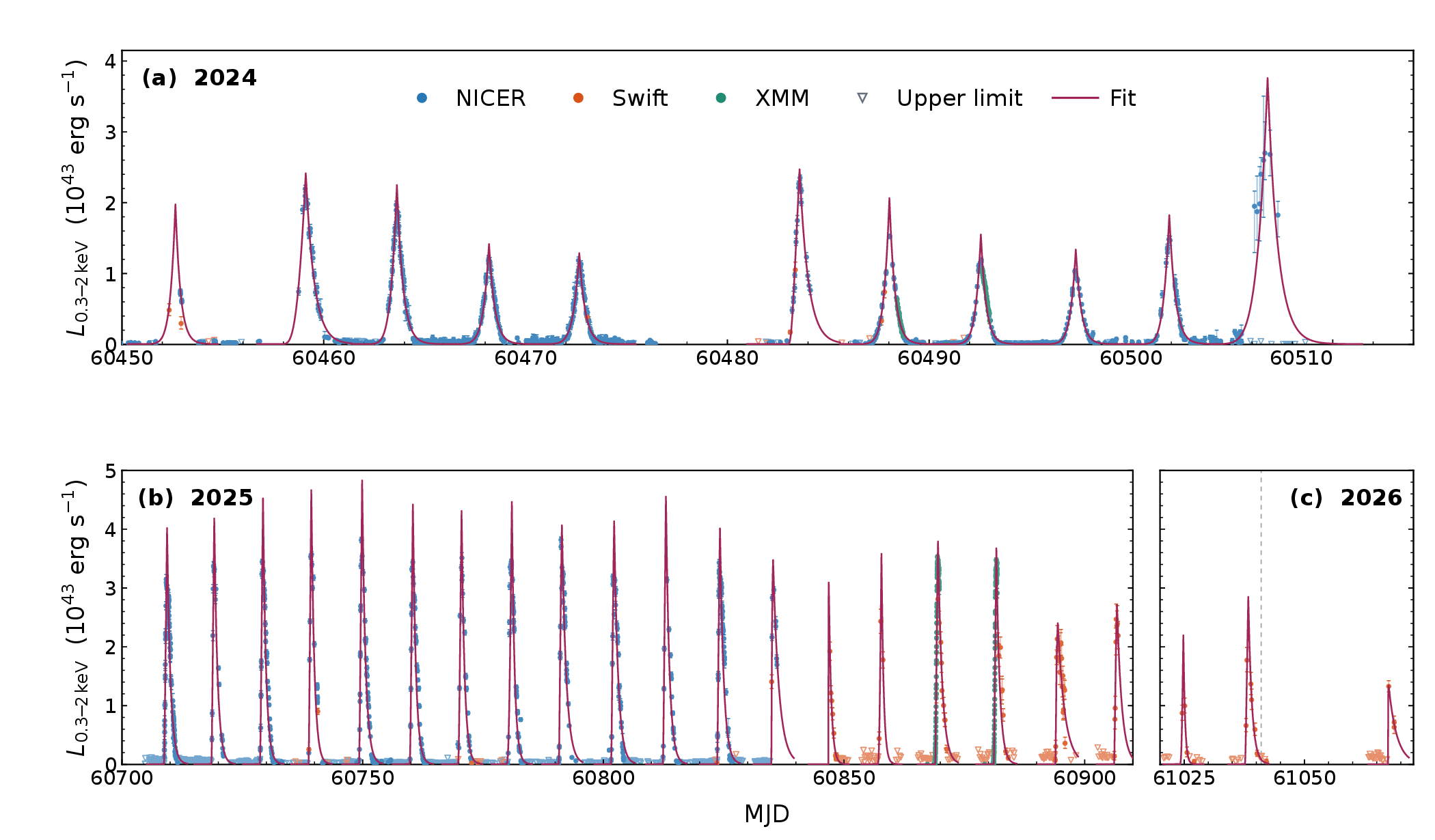}
	\caption{Observed 0.3--2\,keV X-ray luminosity light curves of Ansky and fitted flare profiles. Panel (a) shows the 2024 observations; panels (b) and (c) show the 2025 and 2026 observations, respectively. Blue, orange, and green points represent NICER, Swift/XRT, and XMM-Newton measurements, respectively. Downward-pointing triangles indicate upper limits. Red solid curves show the fitted flare profiles.}
	\label{Efig4}
	\addtocounter{figure}{-1}
\end{figure}

\begin{figure}[p]
	\centering
	\renewcommand{\thefigure}{5}
	\renewcommand{\theHfigure}{extendeddata.5}
	\renewcommand{\figurename}{Extended Data Figure}
	\includegraphics[width=0.95\textwidth]{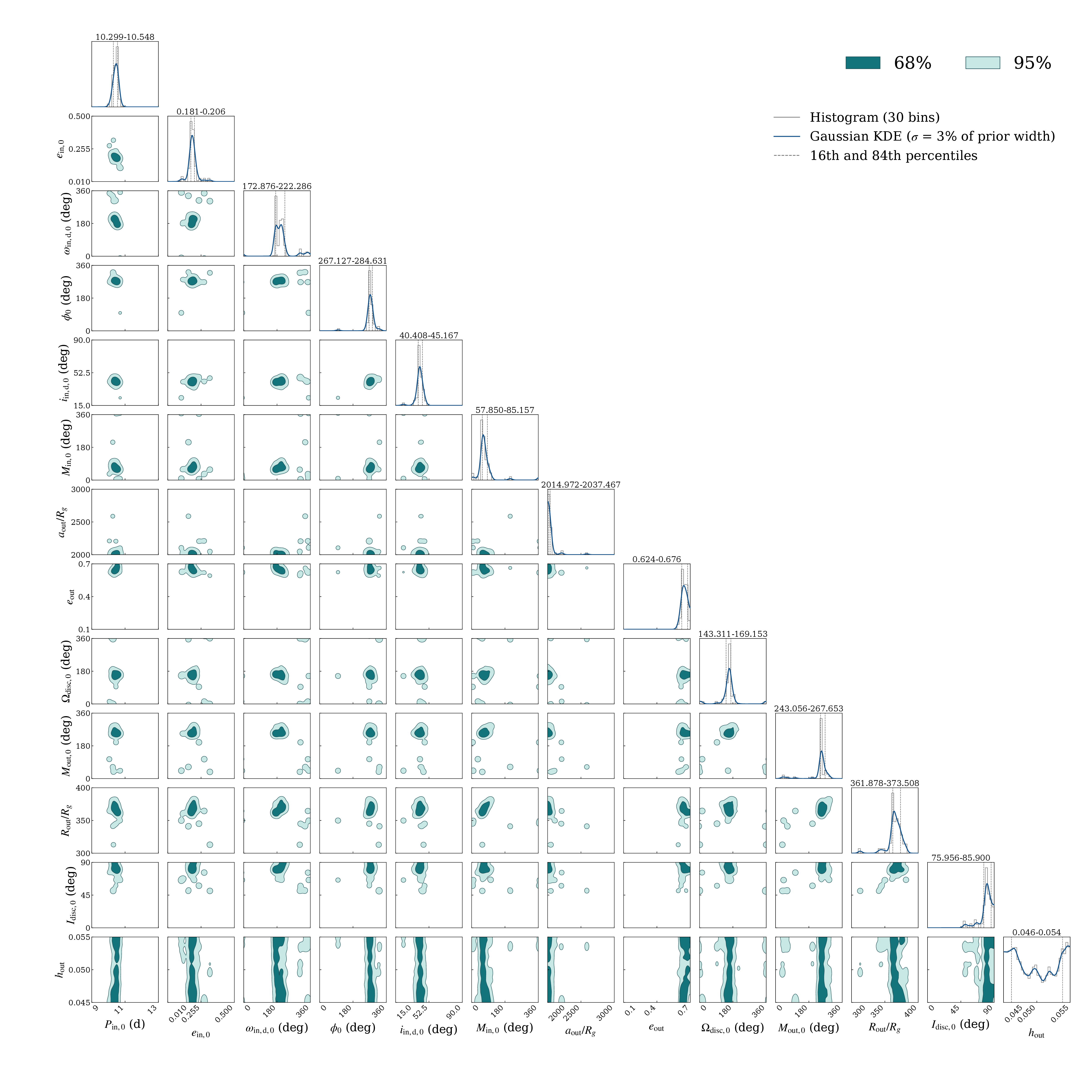}
	\caption{Marginal posterior distributions of the physical parameters from the Ansky timing fit. Diagonal panels show 30-bin histograms (grey) and Gaussian kernel density estimates (KDEs, blue), with a smoothing standard deviation equal to 3\% of the corresponding prior width. Vertical dashed lines mark the 16th and 84th percentiles, and the numerical ranges above the panels give these percentile bounds. In the off-diagonal panels, the dark and light contours enclose 68\% and 95\% of the posterior probability, respectively.}
	\label{Efig5}
	\addtocounter{figure}{-1}
\end{figure}

\end{document}